\PassOptionsToPackage{table}{xcolor}
\documentclass[sigconf,screen,nonacm,balance=false]{acmart}

\AtBeginDocument{%
  }

\usepackage{array}
\usepackage{multirow}
\usepackage{xspace}
\usepackage{listings}
\usepackage{tikz}
\usepackage{algorithm}
\usepackage[noend]{algpseudocode}
\usepackage{enumitem}
\usepackage{pifont}
\usepackage[capitalise,nameinlink]{cleveref}
\crefname{algorithm}{Algorithm}{Algorithms}
\usetikzlibrary{matrix,positioning,calc,arrows.meta}

\newif\ifdraft
\draftfalse

\definecolor{MUmber}{HTML}{8C705A}
\definecolor{MBlue}{HTML}{7A93A8}
\definecolor{MStone}{HTML}{B9B3AA}
\definecolor{MCharcoal}{HTML}{4F4B48}
\definecolor{MSage}{HTML}{8FA584}
\definecolor{MOchre}{HTML}{D4A574}
\definecolor{MDeep}{HTML}{5C4433}
\definecolor{MMist}{HTML}{E3E2DE}
\definecolor{MSand}{HTML}{EFE6DA}
\definecolor{MLinen}{HTML}{F5F3EF}

\definecolor{todocolor}{RGB}{204,0,0}
\definecolor{figcolor}{HTML}{6E6862}

\ifdraft
  \newcommand{\todo}[1]{{\color{todocolor}\textbf{[TODO:} #1\textbf{]}}}
  
\else
  \newcommand{\todo}[1]{}
  
\fi

\newsavebox{\ylsavebox}

\newcommand{\tool}{\textit{Ichnia}\xspace}
\newcommand{\Gone}{$\mathcal{G}_1$\xspace}
\newcommand{\Gtwo}{$\mathcal{G}_2$\xspace}
\newcommand{\affect}{\textsc{May\_Affect}\xspace}
\newcommand{\probe}{\textsc{May\_Probe}\xspace}

\newcommand{\Ttrue}{\ensuremath{\top}}
\newcommand{\Tfalse}{\ensuremath{\bot}}
\newcommand{\Tunk}{\ensuremath{?}}
\newcommand{\Pred}[2]{\ensuremath{\mathsf{#1}(#2)}}
\newcommand{\val}[1]{\ensuremath{\textsc{#1}}}

\newcommand{\headrow}{\rowcolor{MMist}}
\newcommand{\oursrow}{\rowcolor{MSand}}
\newcommand{\grouprow}{\rowcolor{MLinen}}
\newcommand{\best}[1]{{\color{MDeep}\textbf{#1}}}

\newcommand{\para}[1]{\smallskip\noindent\textbf{#1}\hspace{0.4em}}
\newcommand{\finding}[1]{\smallskip\noindent\fcolorbox{black}{MLinen}{\parbox{0.955\linewidth}{\small\textit{#1}}}\smallskip}
\newcommand{\tightpar}{\looseness=-1\relax}
\newif\iftightall \tightallfalse 
\AddToHook{env/thebibliography/begin}{\tightallfalse}
\AddToHook{para/begin}{\iftightall\ifdim\hsize=\columnwidth\looseness=-1\emergencystretch=0pt\relax\fi\fi}
\newcommand{\eg}{e.g.,\xspace}
\newcommand{\ie}{i.e.,\xspace}

\renewcommand{\Tunk}{\ensuremath{\texttt{UNKNOWN}}}

\begin{document}

\title{\tool: Semantic Effect Oracles for Black-Box Broken Access Control Detection in Web Applications}

\author{Ruozhao Yang}
\email{ruozhaoyang@gmail.com}
\affiliation{%
  \institution{Singapore Management University}
  \country{Singapore}
}

\author{Jiongchi Yu}
\email{jiongchiyu@gmail.com}
\affiliation{%
  \institution{Nanyang Technological University}
  \country{Singapore}
}

\author{Yuqiang Sun}
\email{yuqiang.sun@ntu.edu.sg}
\affiliation{%
  \institution{Nanyang Technological University}
  \country{Singapore}
}

\author{Junjie Wang}
\email{junjie.wang@tju.edu.cn}
\affiliation{%
  \institution{Tianjin University}
  \country{China}
}

\author{Xiaofei Xie}
\email{xfxie@smu.edu.sg}
\affiliation{%
  \institution{Singapore Management University}
  \country{Singapore}
}

\renewcommand{\shortauthors}{Yang et al.}



\begin{abstract}
\label{sec:abstract}
Broken access control (BAC) vulnerabilities have long ranked among the most critical threats to Web applications and the leading risks in the OWASP Top 10. They allow attackers to bypass intended access control policies and perform unauthorized operations on protected resources, threatening data confidentiality and business integrity. Existing black-box approaches typically verify operation effects by comparing responses or tracking injected request values across subsequent responses. However, these approaches can miss unauthorized operations that change application state or the actions available to users without producing distinctive responses or observable value propagation.

In this paper, we present \tool, a novel black-box approach for detecting BAC vulnerabilities in Web applications. \tool introduces a semantic effect oracle that determines whether unauthorized operations change protected application state. Our key insight is that operation-specific postconditions provide semantic targets for discovering Web-visible evidence of these effects. Based on this insight, \tool first infers the expected postconditions of operations from Web interactions. Next, it uses these postconditions to guide the discovery of executable verification paths through state observations and behavioral probes. Finally, it validates these paths through authorized executions and applies the resulting oracles in unauthorized differential testing. We evaluate \tool on 20 real-world Web applications developed in Java, PHP, and Go. \tool successfully detects 103 BAC vulnerabilities, including 31 previously unknown ones, significantly outperforming state-of-the-art approaches. We responsibly disclosed all newly discovered vulnerabilities. To date, 18 new CVE IDs have been assigned.

\end{abstract}

\maketitle

\section{Introduction}
\label{sec:intro}

Modern Web applications, such as e-commerce, healthcare, and collaboration platforms, manage large volumes of sensitive data, including personal identities, medical records, and orders, which makes them attractive targets for unauthorized data access and manipulation. Developers deploy access control checks to protect these resources. When such checks are missing or incorrectly implemented, the application exposes Broken Access Control (BAC) vulnerabilities~\cite{cwe284}, which have ranked as the most critical category in the OWASP Top~10 since 2021~\cite{owasp2021,owasp2025}.

Existing BAC detection approaches fall into white-box and black-box categories. White-box techniques~\cite{mocguard,bolaray,pcfinder,bacagent} analyze application source code to identify missing or inconsistent access control checks, which requires source code in a supported language and cannot confirm that a reported flaw is exploitable in the running application. Black-box techniques~\cite{kushnir2021,evocrawl,bacscan,autorize} test a deployed application through its Web interface and produce concrete proof-of-concept requests. They replay an operation with an unauthorized user's session and, for a state-changing operation, use an \emph{effect oracle}~\cite{barr2015oracle} to determine whether the replay produced the expected change on the target resource. Existing oracles rely on the similarity of direct responses~\cite{autorize,kushnir2021,evocrawl} or the propagation of injected request values~\cite{bacscan}.

However, these signals can disagree with the effect in both directions. They reveal an effect only when it is visible in the replayed exchange itself or in a value that the request carries. Many state-changing operations offer neither: a successful execution can return the same response as a denied one, and an operation that alters a status, a relation, or a permission submits no value that later reappears. Such vulnerabilities remain undetected. Conversely, an application may answer a denied request with a response that resembles the authorized one, and the oracle then reports a vulnerability that does not exist. The underlying cause is that these oracles are fixed in advance, independent of what each operation is meant to change. A reliable effect oracle instead requires determining what an operation should change and which Web interactions can reveal that change, yet applications rarely document the expected effect, and evidence of it may emerge only through subsequent interactions. This raises our core research question: \emph{How can we construct reliable effect oracles for Web operations in a black-box setting?}

Web interfaces offer clues to an operation's expected effect. From button labels, form fields, and the surrounding page context, we can infer a \emph{postcondition} that describes what should hold after the operation succeeds. Our key insight is that \emph{operation-specific postconditions provide semantic targets for discovering Web-visible evidence of operation effects}. We call the interactions that provide such evidence \emph{witnesses}.
Constructing an oracle on this basis presents three challenges:
\begin{itemize}[leftmargin=*,topsep=2pt,itemsep=1pt]
  \item \textbf{C1:} \emph{How can we accurately infer what an operation should change?} A user action may issue several requests, and one endpoint may serve different operations depending on its parameters, so the operation must first be identified. Its direct effect must then be separated from consequences that follow only in some application states.
  \item \textbf{C2:} \emph{How can we find a witness for the expected effect?} Few interactions reveal the state that the postcondition describes. Requests with the same structure may concern different objects, and what they return depends on the observing account.
  \item \textbf{C3:} \emph{How can we determine whether a candidate witness reliably indicates the effect?} Even on the correct object and under the correct observer, the same observation may arise whether or not the operation took place. A check is reliable only if its result changes with the operation.
\end{itemize}

To overcome these challenges, we propose \tool{}, a black-box approach that constructs semantic effect oracles in three steps. First, \emph{expected effect inference} (C1) identifies each business operation and its target from the interface action that triggered its requests and expresses the direct effect as a postcondition, separate from its conditional consequences. Second, \emph{effect-guided witness retrieval} (C2) uses the postcondition to select the interactions that could reveal the effect and resolves each to its target object and observer role. Third, \emph{control-based calibration} (C3) accepts a candidate oracle only if it consistently reports that the postcondition holds after an authorized execution and does not hold in a matched execution that omits the operation. The calibrated oracles then test whether an unauthorized user can produce the same protected effect.

We evaluate \tool{} on 20 real-world Web applications developed in Java, PHP, and Go. \tool{} detects 103 BAC vulnerabilities, including 31 previously unknown ones. On known vulnerabilities, \tool{} improves recall from 53.25\% for BACScan~\cite{bacscan}, the strongest black-box baseline, to 93.51\% at comparable precision. We responsibly disclosed all newly identified vulnerabilities. To date, 18 have been assigned CVE IDs.

In summary, our main contributions are:
\begin{itemize}[leftmargin=*,topsep=2pt,itemsep=1pt]
  \item We formulate the oracle problem in black-box BAC detection as constructing an operation-specific check from an expected postcondition and its Web-visible witnesses.
  \item We propose \tool{}, a black-box framework that infers the expected effect of each operation, retrieves candidate witnesses for it, and calibrates the resulting oracles through authorized executions and matched controls.
  \item We evaluate \tool{} on 20 widely used open-source applications and detect 31 previously unknown BAC vulnerabilities, 18 of which have been assigned CVE IDs.
\end{itemize}

\section{Problem Statement}
\label{sec:background}

\subsection{Broken Access Control (BAC) Vulnerability}
\label{sec:bac}

A broken access control (BAC) vulnerability arises when a Web application fails to enforce its intended access control policy, allowing a user to perform an operation on a protected resource without the required permission~\cite{nist800162,cwe284,owasp2021}. The protected effect depends on the operation~\cite{bacscan}. For a read operation, disclosure of the protected content to the unauthorized user is directly observable in the response. For a state-changing operation, the effect is a change in application state, such as the removal of a member from a repository. This change may become visible only through a subsequent interaction or to a different user.

\subsection{Existing Black-Box Oracles and Limitations}
\label{sec:existing-oracles}
\label{sec:differential}
\label{sec:limitations}

\para{Response-based oracles.}
Black-box detectors commonly compare responses when authorized and unauthorized users attempt the same operation~\cite{kushnir2021,rennhard2022,evocrawl,autorize}. For a read, protected content in the unauthorized user's response can directly establish disclosure. For a state-changing operation, response similarity is informative only if the responses reflect the outcome. An application may return the same redirect whether an operation succeeds or fails. Conversely, it may return different content to different users even when their operations produce the same change.

\para{Value-propagation oracles.}
BACScan~\cite{bacscan} looks beyond the immediate response by replacing a request value with a unique token and tracking it in subsequent responses. It identifies a page where the token's appearance or disappearance can indicate whether a modification took effect. This requires a replaceable input value and a subsequent observation in which that value is visible. An operation on an existing object may require a valid object identifier, precluding substitution with a tracking token. Even when substitution is possible, the effect may be visible only through behavior. A password change, for instance, can accept a unique new password without displaying it in any subsequent response.

\subsection{Threat Model}
\label{sec:threat}

We consider a remote attacker who interacts with a Web application anonymously or through a regular user account. The attacker can issue HTTP requests using information available from public pages or through the attacker's own session. We assume that authentication and session management are secure and that the attacker has no access to another user's credentials or session. The attacker's goal is to read protected data or change application state in violation of the intended access control policy. The attacker may access another user's private resources within the same role (horizontal BAC) or perform an operation reserved for a more privileged role (vertical BAC)~\cite{mace,bacagent}. An unauthorized read exposes protected data to the attacker. The effect of an unauthorized state change may become visible only in a subsequent Web interaction or only to another user, such as the owner of the affected resource.

Like other black-box detectors~\cite{bacscan,autorize}, \tool{} is run by the application owner or an authorized tester on a resettable test deployment. The tester provides accounts on both sides of each privilege boundary and a \emph{permission basis}, \ie role rules and ownership relations from the documentation and default configuration that state which subjects may produce which effects. Victim and administrator accounts only prepare states and observe effects, whereas the tested request is always issued with the attacker's session. Target identifiers are taken from authorized executions, so a report shows that the application fails to enforce authorization for a given identifier, not how an attacker obtains that identifier.

\subsection{Real-World BAC Example}
\label{sec:examples}

\begin{figure}[t]
\centering
\includegraphics[width=0.85\linewidth]{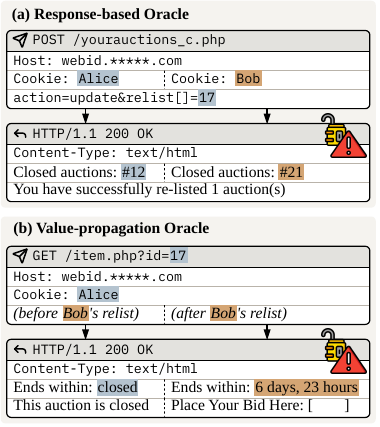}
\caption{Relisting a closed auction in WeBid. (a)~The responses show the requester's own auction list and a success message. (b)~The target auction's detail page reveals its status change after Bob's relist request.}
\label{fig:example}
\end{figure}

\Cref{fig:example} shows a BAC vulnerability in WeBid~\cite{webid} that allows Bob to relist Alice's closed auction without permission. As shown in \Cref{fig:example}(a), the response reports that one auction was relisted, but the count reflects the number of auctions submitted in the request and does not confirm that Alice's auction reopened. The response also lists the requester's own closed auctions, so Alice and Bob can receive different responses even when their operations produce the same effect. Value propagation faces a separate obstacle. BACScan reports missing a WeBid relist vulnerability because replacing the required integer auction ID with a unique string token invalidates the operation~\cite{bacscan}. The effect is nevertheless visible on the target auction's detail page (\Cref{fig:example}(b)). Before Bob's relist, Alice sees \textit{``This auction is closed''}; afterwards, the same page shows the remaining time and a bid form: her auction has reopened.

\section{Overall Idea}
\label{sec:overview}

In this paper, we propose a black-box approach that constructs operation-specific effect oracles for detecting BAC vulnerabilities in Web applications. We first revisit the detection problem (\S\ref{sec:oracle-def}), introduce our key observations (\S\ref{sec:insight}), and discuss the challenges and our solutions (\S\ref{sec:challenges}).

\subsection{Rethinking Black-Box BAC Detection}
\label{sec:oracle-def}

\tightpar Detecting state-changing BAC vulnerabilities requires determining whether an unauthorized operation produced its expected effect. This requires an oracle that links the effect to observable evidence.

\para{Root Cause Analysis.}
A successful operation produces an application-specific state change. Response comparison and value propagation may fail to capture this change (\S\ref{sec:limitations}). For example, relisting a closed auction in WeBid changes its status to open. The request identifies the auction through an integer ID, which cannot be replaced with a tracking token without invalidating the operation (\Cref{fig:example}).

\para{Terminology and Formalization.}
We define an \emph{effect oracle} as a procedure that uses observations from the Web interface to determine whether an operation produced its expected effect. To construct such an oracle, we define an \emph{oracle plan} as a four-element tuple: $\pi=\langle o,\varphi,\rho,w\rangle$.
\begin{itemize}[leftmargin=*,topsep=2pt,itemsep=1pt]
  \item \textbf{Operation ($o$).} A business action under test, such as relisting an auction or removing a repository member. An operation may involve multiple HTTP requests, and a single endpoint may support different operations depending on request parameters.
  \item \textbf{Effect ($\varphi$).} The expected result of the operation, expressed as a \emph{postcondition} over application state, such as $\mathit{AuctionStatus}(a)=\mathrm{OPEN}$ for an auction $a$. Effects include attribute changes, object creation or deletion, relation changes, and capability changes.
  \item \textbf{Role ($\rho$).} The observer role required to evaluate $\varphi$, including its relationship to the target object or affected subject. The observer may differ from the operator and is bound to a concrete account at test time.
  \item \textbf{Witness ($w$).} The Web interactions that provide evidence for evaluating $\varphi$ under $\rho$. A witness can verify the effect through direct state observations, such as inspecting an auction's status or a member list, or through behavioral probes, such as attempting to log in with a new password.
\end{itemize}

Given an instantiated plan, the \emph{semantic effect oracle} $\Omega$ executes $w$ and checks whether the resulting observations satisfy $\varphi$ under $\rho$. It returns TRUE (\Ttrue) when the evidence indicates that the postcondition holds, FALSE (\Tfalse) when the evidence indicates that it does not hold, and \Tunk{} when the available evidence is insufficient.

\subsection{Key Insight and Observations}
\label{sec:insight}

Our key insight is that \emph{an operation's expected postcondition guides the search for its witnesses}. The postcondition identifies what should change on the target object or for the affected user. This gives the tester a concrete basis for identifying Web interactions that could reveal the change.

\para{Observation I: Web interfaces are rich in semantic cues about business operations.}
\tightpar Button labels and form fields describe the actions available to users. The surrounding page identifies the objects those actions apply to and can indicate their current state. In WeBid, for example, the ``Re-list'' control appears in a list of closed auctions, and the \texttt{relist[]} parameter identifies the selected auction. Together, these cues suggest that relisting should reopen that auction. 

\para{Observation II: Web interactions can yield evidence of an operation's effect.}
A change in application state may become visible only in a later interaction. The application may display the updated state on another page, or an action that depends on that state may begin to succeed. The WeBid detail page in \Cref{fig:example}(b) is such an observation.

\para{Observation III: LLMs can draw on prior knowledge to interpret Web operations and their likely effects.}
Prior work shows that language models can use page context to relate natural-language instructions to relevant Web actions~\cite{deng2023mind2web,zheng2024seeact}. They can also draw on knowledge of website functionality to predict how a page may change after an action~\cite{gu2025webdreamer}. In the auction example, the connection between ``Re-list'' and ``Place Your Bid'' depends on knowing that reopening an auction allows bidding to resume.

\subsection{Challenges and Solutions}
\label{sec:challenges}
\label{sec:solution}

\para{Challenge I: How can we accurately infer what an operation should change?}
Inferring the expected effect first requires identifying the business operation represented by the recorded requests. A single user action may issue several requests, including background updates, and requests to the same endpoint may invoke different operations depending on their parameters. Even when the operation is clear, its direct effect can be confused with a conditional consequence. Removing a repository member ends the user's membership, but the user may retain read access through another permission. An oracle that requires loss of read access would then miss a successful removal.

\emph{Solution.} We associate recorded requests with the interface actions that triggered them. The LLM uses the triggering control, surrounding form and page, and request parameters to identify the operation and its target. A schema based on the kinds of state change defined in \S\ref{sec:oracle-def} then guides the model to express the direct effect as a parameterized postcondition and to record conditional consequences separately with their conditions.

\para{Challenge II: How can we find a witness for the expected effect?}
The postcondition specifies what must hold for the target object. Finding a witness requires determining which recorded interactions could reveal that state. Request structure helps narrow the search, but requests with the same structure may concern different objects, and the information returned may depend on the observing account. Selecting a witness thus requires both identifying a relevant type of interaction and resolving its target and observer role.

\emph{Solution.} We organize the recorded interactions into summaries of shared request structures and retain the concrete instances associated with each summary. Given a postcondition, we first retrieve summaries of interactions that may expose the relevant state or behavior. We then consult instances of the selected interactions to determine how they identify the target object and what evidence is available under the observer role.

\para{Challenge III: How can we determine whether a candidate witness reliably indicates the effect?}
Even an interaction involving the correct object and observer can yield ambiguous evidence. A member may be absent from a repository member list because the removal succeeded or because the list already hid that member from the observer. In the latter case, a check based on absence would indicate success even if the operation were omitted. Validating the check requires establishing that it distinguishes these outcomes.

\emph{Solution.} We calibrate each candidate oracle on paired runs that start from equivalent states in which the postcondition is false. An authorized user performs the target operation in one run. In the matched control, the operation is omitted. We execute the same witness under the same observer role in both runs. A candidate passes calibration if it returns TRUE after the authorized execution and FALSE in the control for each of $k$ fresh pairs. Its decision logic remains fixed during unauthorized differential testing (\S\ref{sec:phase4}).

\begin{figure*}[t]
\centering
\includegraphics[width=0.95\textwidth]{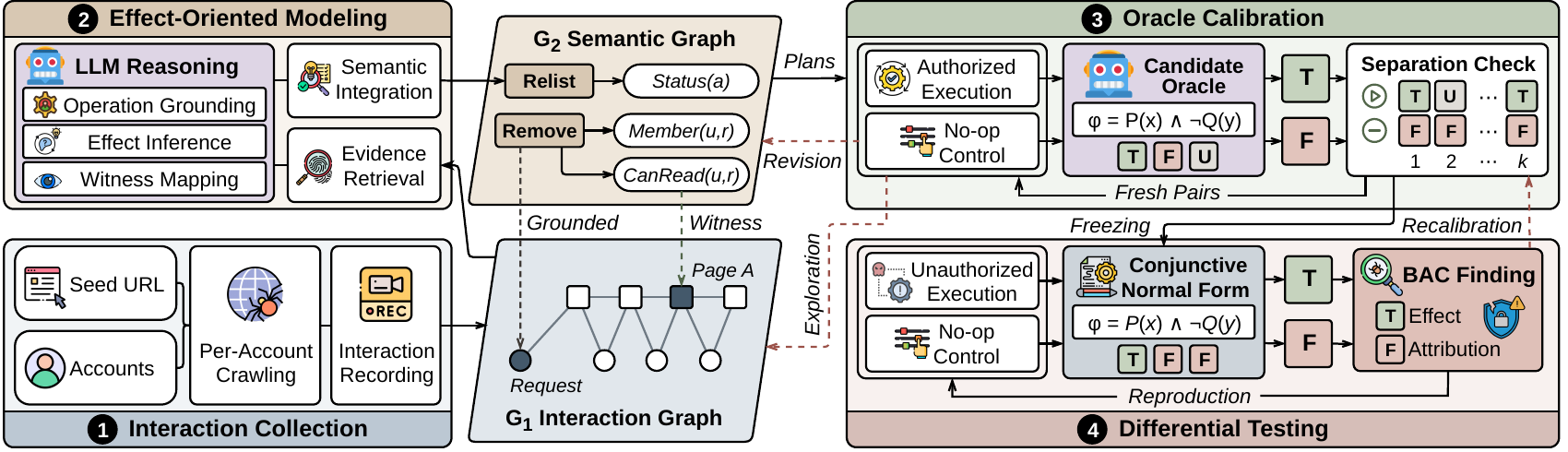}
\caption{Overview of \tool.}
\label{fig:architecture}
\end{figure*}

\section{Design of \tool}
\label{sec:design}
In this section, we present the design details of \tool. As shown in \Cref{fig:architecture}, \tool consists of four phases, and \Cref{alg:ichnia} in \Cref{app:algorithm} summarizes how they interact for each operation.
\begin{itemize}[leftmargin=*,topsep=2pt,itemsep=1pt]
  \item \textbf{Web Interaction Collection} (\S\ref{sec:phase1}) records requests and their interaction context in a Web interaction graph \Gone.
  \item \textbf{Effect-Oriented Semantics Modeling} (\S\ref{sec:phase2}) infers operations, expected effects, and candidate witnesses in a business semantics graph \Gtwo.
  \item \tightpar \textbf{Calibrated Effect Oracle Construction} (\S\ref{sec:phase3}) turns candidate witnesses into oracles validated against no-operation controls.
  \item \textbf{Unauthorized Differential Effect Testing} (\S\ref{sec:phase4}) applies the fixed oracles to unauthorized executions and matched controls.
\end{itemize}

\subsection{Web Interaction Collection}
\label{sec:phase1}

In this phase, \tool collects the Web interactions that the application exposes to its authorized users. As observed in \S\ref{sec:insight}, semantic cues appear in two forms, namely the requests issued through links, buttons, and forms, and their interaction context, \ie the surrounding pages, element text, and identities. This phase involves no LLM and makes no semantic or BAC judgment.

\subsubsection{Interaction Exploration}
Black-box scanners typically explore an application by following links and submitting forms~\cite{doupe2010johnny,blackwidow,evocrawl}, which rarely reaches operations that require a confirmed identity or an application-specific workflow. Building on Crawlee and Playwright~\cite{crawlee,playwright}, \tool therefore explores with identity-aware sessions, isolated state, and declared workflow seeds.

\para{Session Establishment.} For each authorized account, \tool establishes a session in an isolated browser context from a prepared session, a recorded login script, or configured credentials, and confirms the identity through a configured check. A context whose identity cannot be confirmed is never treated as authorized and is recorded as a coverage gap. Snapshot restoration isolates business changes made during exploration from later phases.

\para{Interaction Crawling.} \tool then executes the links, buttons, and forms of each page and re-extracts the page after every action to follow multi-step flows. It records requests of every method, since some GET requests change state~\cite{bacscan}, and associates each request with the action that issued it. Declared workflow seeds supply the inputs and steps of specific workflows within the budget in \Cref{app:config}.

\subsubsection{Interaction Graph Construction}
\tool organizes the recorded interactions into \Gone at two levels. An \emph{interaction instance} $i=\langle u, p, e, \mathit{req}, \mathit{resp}\rangle$ preserves the evidence of one execution, namely the account $u$, the page $p$ with its DOM before and after the action, the element $e$ with its form inputs, and the full request and response. An \emph{aggregated node} groups the instances that share a method, path, and parameter structure, and records the pages and actions that use them. For example, the relist requests for auctions~17 and~23 share one node, whereas each instance keeps its own page and response. Later phases thus search aggregated nodes first and expand only the instances of a given object, identity, and time range.

\subsection{Effect-Oriented Semantics Modeling}
\label{sec:phase2}

Supplying all recorded interactions to the LLM at once would bury the relevant evidence in a long context, known as the lost-in-the-middle problem. Following the on-demand policy inference of BACAgent~\cite{bacagent}, \tool therefore supplies only the interactions that the current inference step requires. The LLM interprets evidence and fills the Operation, Effect, and Witness records specified in \Cref{app:schema}, whereas code retrieves evidence from \Gone, checks references and bindings, and assembles the oracle plans $\pi=\langle o,\varphi,\rho,w\rangle$ defined in \S\ref{sec:oracle-def}. Every record remains a hypothesis linked to its cited evidence until Phase~3 tests it.

\subsubsection{Business Operation Grounding}
\label{sec:grounding}
Modern Web applications widely reuse endpoints. In WeBid, for example, a single form relists, sells, or deletes an auction depending on which checkbox is ticked. An aggregated node is then a structural group rather than a business operation, and its variants differ only in parameter names or values whose meaning appears elsewhere in the interface. Given the request alone, an LLM tends to name an operation after its path or to assign all variants the same meaning. Our intuition is that the interface that issues a request also explains it. \tool thus grounds operations in their interaction context in two steps.

\para{Interaction Context Construction.} For each aggregated node, code first constructs its \emph{interaction context}, including the request structure, parameter variants, button and form text, page titles, identities, and action-request associations. For requests to one endpoint that differ in parameter names or values, it further builds a \emph{variant contrast} that places the instances of each variant side by side with their pages.

\para{Context-based Operation Analysis.} Given this context and the Operation schema, the LLM decides whether the node carries one or several operations, and which requests of a click execute the operation rather than refresh the page. When information is missing, the LLM names the gap and code returns the instances or DOM fragments that fill it, whereas unresolved assignments are recorded rather than guessed. The resulting Operation record $o$ assigns each entity its role and binds semantic variables to recorded parameter locations, so that later phases instantiate tests without inventing identifiers. Read operations are grounded as well because they serve as observation entries, and operations that change state become the \emph{state-changing candidates}.

\begin{figure}[t]
\centering
\includegraphics[width=0.9\linewidth]{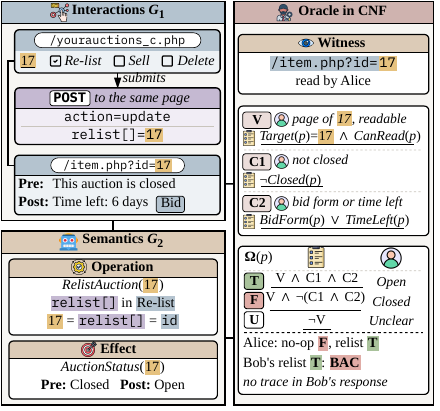}
\caption{Running example: constructing the effect oracle for relisting an auction in WeBid, from \Gone (upper left) and the records in \Gtwo (lower left) to the effect oracle in CNF (right)}
\label{fig:running}
\end{figure}

\para{Running Example.} As shown in the left part of \Cref{fig:running}, Alice's relist request to \texttt{/yourauctions\_c.php} carries only \texttt{action=update} and an integer under \texttt{relist[]}, and the same form also submits \texttt{sell[]} and \texttt{delete[]}. The request alone reveals neither which object the integer identifies nor what the operation should change. The interaction context resolves both, since the ``Closed auctions'' page places the checkbox with value~17 in the ``Re-list'' column and the same row links to \texttt{/item.php?id=17}. Guided by this context, the LLM grounds the \texttt{relist[]} variant as $\textit{RelistAuction}(a)$, separate from selling and deleting, assigns Alice as the operator who owns $a$, and binds $a$ to both the \texttt{relist[]} value and the \texttt{id} of the detail page.

\subsubsection{Expected Effect Inference}
\label{sec:effect-inference}
Whereas grounding can rely on the interface elements that issue a request, effect inference must state what the operation changes, which the request and its response rarely reveal. Our intuition is that a postcondition specifies the state that an operation must establish~\cite{hoare1969,ocl24}, and thus gives a precise target for checking whether the operation took effect. \tool infers each effect $\varphi$ along its dimensions and its conditions.

\para{Effect Dimension Analysis.} \tool provides the LLM with four \emph{effect dimensions}, namely attribute change, object creation or deletion, relation change, and capability change. The list prompts systematic consideration and is not claimed to be exhaustive. The LLM retains the dimensions that apply to the Operation record and its evidence, and states each change as a postcondition over semantic variables rather than concrete identifiers. It uses disjunction only for genuine business alternatives and keeps uncertain interpretations as separate hypotheses. For example, the effect of relisting $a$ is $\varphi \equiv \Pred{AuctionStatus}{a}=\val{Open}$.

\para{Condition Analysis.} Whereas the dimensions state what changes, the conditions state when the change is expected. The LLM separates the \emph{direct effect} from \emph{conditional consequences}, marks each condition as concerning the pre-state, the observation time, or the environment, and keeps each consequence with its supported conditions instead of merging it into the direct effect. For example, removing a membership directly yields $\neg\Pred{Membership}{u,r}$, whereas $\neg\Pred{CanRead}{u,r}$ holds only if $u$ has no other source of read permission. Likewise, relisting requires $\Pred{AuctionStatus}{a}=\val{Closed}$ beforehand, and a relisted WeBid auction stays suspended rather than open when the relist fee is configured to be paid later.

\subsubsection{Effect-guided Witness Retrieval}
\label{sec:retrieval}
For a given effect, only a few recorded interactions can reveal it, and they must be bound to the same object. Our intuition is that the postcondition itself determines what must be observed, and hence which interactions are relevant. \tool therefore retrieves the witness $w$ of each effect on demand. From the postcondition, the LLM first states \emph{observation needs} in order of directness, \ie reading the attribute, checking existence or a relation in a detail or list view, or attempting a subsequent action whose result depends on the state. For each need, code retrieves a few aggregated nodes from \Gone through navigation links, object links, parameter relations, and page text, which jointly constrain where the effect is observable and which objects the observation must bind. Only when these summaries are insufficient does \tool expand concrete instances, such as the detail page of auction~17 before and after a relist, and it reduces a long page to the DOM fragments that the LLM requests.

The LLM then fills a Witness record that explains why the observation reflects the target state. The record states the \emph{bindings} between the variables of the effect and the observation, \eg the same auction $a$ in the relist and detail requests, and the \emph{conditions} under which the observation is valid, \eg the observer $\rho$ being able to read the auction. A plausible observation without an entry in \Gone is kept as \texttt{needs\_discovery} for directed exploration in Phase~3. Finally, code integrates all records into \Gtwo, whose nodes are operations and \emph{parameterized states} (predicates over semantic variables, \eg $\Pred{AuctionStatus}{a}$), linked by \affect edges from Effect records and \probe edges from Witness records, and assembles each plan $\pi$ after checking references and bindings (\Cref{app:schema}).

\subsection{Calibrated Effect Oracle Construction}
\label{sec:phase3}

In this phase, \tool turns candidate plans into executable oracles and determines which of them discriminate the target effect. As discussed in \S\ref{sec:challenges}, the evidence for this decision comes from authorized executions of the operation and from matched executions in which it is omitted. This phase makes no authorization decision.

\subsubsection{Executable Oracle Construction}
\tightpar Executing a plan requires the concrete pages, identifiers, and tokens of the current state, which exist only at run time. A check written from the plan alone may observe the wrong object, rely on invented values, or mistake a failed observation for absence. \tool therefore lets the LLM work on real pages and responses, while code binds and runs the check.

\para{Plan Instantiation.} Code retrieves the requests and prerequisite paths of the operation from \Gone and binds the operator, target, observer, and affected subject to concrete accounts and objects. The LLM may propose missing preparation steps, but runtime identifiers, tokens, and inputs are always extracted from real responses. Two values denote the same object only through a recorded link, such as an identifier returned by one interaction and used by the next. State preparation then establishes that the postcondition does \emph{not} yet hold while its conditions do, \eg a closed auction that the authorized account may relist. A plan enters calibration only if all roles are bound and every runtime value has a recorded source.

\para{Path and Predicate Construction.} \tool then builds the \emph{observation path} that reaches the observation point, the \emph{extractor} that isolates evidence about the bound target, and the \emph{decision logic} that relates this evidence to the postcondition. Code reuses recorded requests wherever possible. When a path, locator, or extraction is missing, the LLM inspects the real page and returns a bounded sequence of actions (navigate, click, fill, send, wait) and checks (extract, match, compare, combine). Failures are returned with the failing step and the actual page for bounded local repairs. The resulting oracle evaluates an instance $x$ as $\Omega_\pi(x)\in\{\Ttrue,\Tfalse,\Tunk\}$. To make this decision explicit, code normalizes the decision logic into conjunctive normal form (CNF) over \emph{atomic checks} on the extracted evidence. Each clause $C_j=\bigvee_k \ell_{jk}$ collects alternative evidence for one conjunct of $\varphi$, and a validity guard $V$ requires that the observation is bound to the target and readable by the observer. The oracle then returns
\begin{equation*}
\Omega_\pi(x)=
\begin{cases}
\Ttrue & \text{if } V(x)=\Ttrue \wedge \bigwedge_j C_j(x)=\Ttrue,\\
\Tfalse & \text{if } V(x)=\Ttrue \wedge \bigwedge_j C_j(x)=\Tfalse,\\
\Tunk & \text{otherwise,}
\end{cases}
\end{equation*}
where the connectives follow strong Kleene semantics, so a check without a valid observation contributes \Tunk{} rather than \Tfalse. Timeouts, missing fields, an unlocatable target, or an observer that has lost access therefore never yield \Tfalse. CNF keeps alternative witnesses as disjunctions within a clause rather than conjoining them, and it lets a failing calibration round name the responsible clause. As shown in the right part of \Cref{fig:running}, the relist oracle on \texttt{/item.php?id=17} has the guard $V\equiv\mathit{Target}(p)=17\wedge\mathit{CanRead}(p)$ and the clauses $C_1\equiv\neg\mathit{Closed}(p)$ and $C_2\equiv\mathit{BidForm}(p)\vee\mathit{TimeLeft}(p)$. It thus returns \Ttrue{} for an open auction that shows only one of the two indicators.

\subsubsection{Control-based Calibration}
An executable oracle is not necessarily a discriminating one. A list may be cached, a probe may alter state, and an LLM that both proposes an effect and reads its evidence can confirm its own hypothesis. Our intuition is that an observation that reflects the effect must change with the operation, and only with the operation, under matched conditions. \tool therefore tests what each oracle reports when the effect does and does not occur.

\begin{table}[t]
\centering
\caption{Calibration outcomes of a candidate oracle in one round, by its verdicts in the authorized and no-operation branches, and the step to which each failure is routed.}
\label{tab:calibration}
\footnotesize
\setlength{\tabcolsep}{3pt}
\begin{tabular}{@{}cc>{\raggedright\arraybackslash}p{0.62\linewidth}@{}}
\toprule
\headrow \textbf{Authorized} & \textbf{No-op} & \textbf{Diagnosis and Routing} \\
\midrule
\oursrow \Ttrue & \Tfalse & round passes, confirm on a fresh matched pair \\
\Ttrue & \Ttrue & cached, shared, or over-broad observation, back to witness retrieval \\
\Tfalse & \Tfalse & failed path or unmet initial state, repair or re-prepare, else back to effect inference \\
\Tfalse & \Ttrue & inverted bindings or decision logic, back to plan instantiation \\
\multicolumn{2}{c}{either branch \Tunk} & repair execution or conditions, no conclusion in this round \\
\bottomrule
\end{tabular}
\end{table}

\para{Matched-branch Calibration.} For each candidate oracle, \tool prepares a matched pair of instances, either the same object restored from a snapshot or two objects whose ownership, membership, timing, and preconditions agree. An authorized subject performs the operation in the \emph{authorized branch} $x^{+}$, whereas the operation is omitted in the \emph{no-operation branch} $x^{-}$, with the same roles, inputs, observation path, and waiting policy. Code then executes the oracle in both branches and interprets the verdicts according to \Cref{tab:calibration}. A round passes only if
\begin{equation*}
\Omega_\pi(x^{+})=\Ttrue \;\wedge\; \Omega_\pi(x^{-})=\Tfalse.
\end{equation*}
For example, a detail-page oracle for relisting passes only if it extracts \val{Open} for the relisted auction and \val{Closed} for its matched counterpart. The LLM neither selects the control nor judges the comparison, and an interference that cannot be excluded leaves the round undetermined.

\para{Confirmation and Refinement.} Since a single round may pass by coincidence, \tool accepts an oracle only after $k$ passing rounds on fresh matched pairs, which exposes dependence on fixed identifiers, stale DOM, or leftover sessions. A failing round is routed back to the step listed in \Cref{tab:calibration}. For example, an auction-list oracle that returns \Ttrue{} in both branches because the list is cached returns to witness retrieval, which then proposes the detail page. Since the control omits the operation rather than attempting it, calibration distinguishes an executed operation from an omitted one, but not from a denied attempt (\S\ref{sec:discussion}). Each accepted oracle is fixed and versioned with its path, decision logic, bindings, and calibration traces, whereas operations without a calibrated oracle are reported as coverage gaps rather than as secure.

\subsection{Unauthorized Differential Effect Testing}
\label{sec:phase4}

In this phase, \tool applies the fixed oracles to unauthorized executions. It involves no LLM, and each verdict follows only from a fixed oracle and the declared permission basis. Specifically, detection proceeds in four steps. First, for each operation, \tool evaluates the permission basis (\S\ref{sec:threat}) as $B(s,o,t)\in\{\textsc{Allow},\textsc{Deny},\textsc{Unclear}\}$, which determines the subjects $s$ that may not produce the effect of $o$ on a target $t$. Second, \tool prepares an instance on which the postcondition does not yet hold and executes the operation with the session of $s$, covering horizontal, vertical, and unauthenticated access with target identifiers taken from authorized executions (\S\ref{sec:threat}). Third, \tool executes a matched no-operation branch and applies the fixed oracle to the test branch $x^{s}$ and the control branch $x^{-}$. Finally, \tool checks three conclusions, namely the effect, its attribution to the unauthorized request, and the permission, and reports a BAC vulnerability only if
\begin{equation*}
\Omega_\pi(x^{s})=\Ttrue \;\wedge\; \Omega_\pi(x^{-})=\Tfalse \;\wedge\; B(s,o,t)=\textsc{Deny}
\end{equation*}
holds without detected interference and reproduces in every configured round. Any other outcome, such as an \textsc{Unclear} permission, an effect in both branches, or a \Tunk{} verdict, ends as a pending review or an undetermined case rather than as secure (\Cref{tab:phase4} in \Cref{app:algorithm}).

\tightpar Status codes, page similarity, and success messages never bypass the oracle, and an oracle that stops working returns to Phase~3 rather than being adjusted to the unauthorized response. Purely read-based BAC, whose protected effect is disclosure, is decided by a separate \emph{read check}. \tool takes an identifying value of the target from the response to the authorized read, excluding values that the testing subject may legitimately read, and checks whether this value appears in the response to the same read from the testing context. The check thus matches concrete victim data rather than page similarity. It misses protected data rendered without any identifying value.

Take the relist operation in \Cref{fig:running} as an example. \tool infers its oracle plan as $\pi=\langle \textit{RelistAuction}(a),\allowbreak \Pred{AuctionStatus}{a}=\val{Open},\allowbreak \textit{Seller},\allowbreak \textit{ItemPageRead}\rangle$, \ie the seller of $a$ performs the relist and \texttt{/item.php?id=$a$} reveals whether $a$ is open. After this oracle passes calibration with Alice's own relists, Bob replays the relist request for Alice's closed auction~17 with his own session and CSRF token. The permission basis denies this operation because auction~17 belongs to Alice. The fixed oracle returns \Ttrue{} for auction~17 and \Tfalse{} for its matched control, and the result is reproduced. \tool therefore reports a BAC vulnerability, although the response to Bob shows only his own closed auctions and no request value appears on the detail page.

\section{Evaluation}
\label{sec:evaluation}

\renewcommand{\finding}[1]{\smallskip\noindent\fcolorbox{black}{MLinen}{\parbox{0.955\linewidth}{\small #1}}\smallskip}

\subsection{Experimental Setup}
\label{sec:setup}

\para{Implementation.} \tool comprises about 18.6K lines of Python. Phase~1 builds on Crawlee and Playwright~\cite{crawlee,playwright}, and the later phases share an executor that drives the browser and issues HTTP requests. All applications and tools run in isolated containers on an Ubuntu~24.04 server with 128 cores and 512 GB of memory.

\para{Benchmark and Ground Truth.} Our benchmark comprises all 20 open-source applications of BACAgent~\cite{bacagent} with at least one reported BAC vulnerability, namely 9 Java, 2 Go, and 9 PHP applications with 45, 5, and 27 known vulnerabilities, respectively. These applications range from 119 to about 81K GitHub stars and from 3K to 582K lines of code, and each is deployed at an affected version. \Cref{tab:benchmark} in \Cref{app:benchmark} lists them in detail. Since BACAgent publishes only per-application counts, we recover the public advisory or issue report matching each known vulnerability and reproduce it through the Web interface. For wechat-applet, these advisories also identify the unnamed repository and its version. All 77 vulnerabilities are reproduced and form our ground truth.

\para{Fixtures and Adjudication.} Since a black-box tool can only test states that exist at run time, we instantiate each known vulnerability before any tool runs. A fixture comprises the accounts at the privilege boundary, the target object, and a scorer-only check that decides from raw HTTP traffic whether the protected effect occurred. All 77 fixtures pass a positive control, in which the exploit succeeds, and a negative control, in which a comparable request is denied. For every tool, reports that match no known vulnerability are replayed on a fresh deployment and verified by two authors, with a third resolving disagreements. Confirmed reports count as true positives and all others as false positives, so a baseline is credited even for a correct report that its own oracle could not confirm.

\para{Accounts, Permission Basis, and Manual Inputs.} Following BACScan~\cite{bacscan}, each application has two victim accounts (a regular user and an administrator) and one attacker account with the regular user's role. Before any run, the authors derive the permission basis of each application, \ie role rules and the ownership relations of the fixture accounts, from its documentation and default configuration. Only Phase~4 uses this basis, and effects without a \textsc{Deny} basis remain pending candidates. All manual inputs, namely login sessions or scripts, workflow seeds, form values, and pre-created objects, are recorded and given to the baselines wherever their interfaces accept them. As detailed in \Cref{app:config}, no configuration contains vulnerability locations, expected witnesses, or labels.

\para{Baselines.} We rerun three black-box detectors in our environment against the same ground truth. \textbf{BACScan}~\cite{bacscan} uses its public release with only the documented configuration fixes. \textbf{EvoCrawl}~\cite{evocrawl} runs with an 8-hour crawl limit and with database feedback disabled to stay black-box. \textbf{Burp Suite with Autorize}~\cite{burpsuite,autorize} (Autorize for short) replays the traffic of a scripted browser and uses a per-application access-denied fingerprint. White-box tools~\cite{bacagent,pcfinder,mocguard,bolaray} require source code and are discussed in \S\ref{sec:related}.

\para{Metrics.} A vulnerability is a distinct combination of an operation, a violated permission relation, and a protected effect. Following BACAgent~\cite{bacagent}, true positives comprise the detected known vulnerabilities $\mathit{TP}_{k}$ and the confirmed previously unknown ones $\mathit{TP}_{u}$, false negatives are the undetected known vulnerabilities, and
\begin{equation*}
\mathit{Prec}=\frac{\mathit{TP}_{k}+\mathit{TP}_{u}}{\mathit{TP}_{k}+\mathit{TP}_{u}+\mathit{FP}},\quad
\mathit{Recall}=\frac{\mathit{TP}_{k}}{N_{k}},
\end{equation*}
where $N_{k}=77$. Undetermined (\Tunk) and invalid instances, pending candidates, insufficiently attributed instances, failed reproductions, and coverage gaps count as neither TP nor FP. An operation without a calibrated oracle is an \emph{abstention}, which counts toward FN if it carries a known vulnerability.

\para{LLM Backends and Budgets.} \tightpar The primary backend is \textit{gpt-6-luna}. To assess model dependence, we also run Claude Opus~4.8, Grok~4.7, and DeepSeek-V4 with identical prompts, budgets, and zero temperature. All budgets were fixed on applications outside the benchmark and are listed in \Cref{app:config}. The key values are 2,000 actions per account for exploration, 2 expansion rounds for semantic modeling, $k=2$ calibration rounds, and 2 reproduction rounds.

\para{Research Questions.} Our evaluation seeks to answer the following four research questions:
\begin{itemize}[leftmargin=*,topsep=1pt,itemsep=0pt]
  \item \textbf{RQ1 (Effectiveness).} How effective is \tool at detecting BAC vulnerabilities in real-world applications?
  \item \textbf{RQ2 (Comparison).} How does \tool compare with state-of-the-art detectors?
  \item \textbf{RQ3 (Efficiency).} What does it cost to run \tool?
  \item \textbf{RQ4 (Ablation).} How does each component contribute to the overall performance?
\end{itemize}

\subsection{RQ1: Effectiveness}
\label{sec:eval-effectiveness}

We first run \tool end-to-end with the primary backend on all 20 applications. \Cref{tab:rq1} summarizes the results. 

\begin{table}[t]
\centering
\caption{Effectiveness of \tool across LLM backends (RQ1). TP: known + previously unknown. Recall is computed over the 77 known vulnerabilities. Undec./Invalid: undetermined and invalid test instances.}
\label{tab:rq1}
\footnotesize
\setlength{\tabcolsep}{3pt}
\resizebox{\linewidth}{!}{%
\begin{tabular}{@{}lccccccc@{}}
\toprule
\headrow \textbf{Backend} & \textbf{\#TP} & \textbf{\#FP} & \textbf{\#FN} & \textbf{Prec (\%)} & \textbf{Recall (\%)} & \textbf{Undec.} & \textbf{Invalid} \\
\midrule
\oursrow gpt-6-luna & \best{103 (72+31)} & \best{6} & \best{5} & \best{94.50} & \best{93.51} & 74 & 30 \\
Claude Opus 4.8 & 99 (70+29) & 7 & 7 & 93.40 & 90.91 & 81 & 33 \\
Grok 4.7 & 93 (67+26) & 8 & 10 & 92.08 & 87.01 & 92 & 37 \\
DeepSeek-V4 & 88 (65+23) & 10 & 12 & 89.80 & 84.42 & 108 & 44 \\
\bottomrule
\end{tabular}}
\end{table}

\para{Result Overview.} With the primary backend, \tool detects 103 BAC vulnerabilities, 72 known and 31 previously unknown, at a precision of 94.50\% and a recall of 93.51\%. It finds known vulnerabilities in all 20 applications and at least one previously unknown vulnerability in each, demonstrating its effectiveness in practice.

\para{Breakdown.} Recall stays high across languages (95.56\% for Java, 92.59\% for PHP, and 80.00\% for Go) and across vulnerability types (92.98\% for state-changing and 95.00\% for read-only ones, the latter judged by the read check of \S\ref{sec:phase4}). \tool detects every known vulnerability in 75\% of the applications. Nevertheless, 21.2\% of the 1,946 state-changing candidate operations obtained no calibrated oracle, and 74 instances remained undetermined and 30 invalid. Importantly, none of them is treated as secure.

\para{Model Dependence.} All backends share the same \Gone and initial states, with model-dependent processing confined to Phases~2 and~3.
Precision ranges from 89.80\% to 94.50\%, and recall from 84.42\% to 93.51\%. Weaker backends primarily lose coverage during operation grounding and effect-witness discovery, yielding fewer calibrated oracles. For example, relative to the default backend, DeepSeek-V4 successfully grounds 11\% fewer operations and finds witnesses for 17\% fewer effects. Its recall is 9.09 percentage points lower, while false positives increase from 6 to 10.

\para{False Positive Analysis.} We analyzed all 6 false positives (3 in Java and 3 in PHP applications). None of them stems from response similarity, and they are mainly caused by two factors. First, 4 arise from oracles bound to a sibling object whose state coincided with the target's during calibration. Both rounds thus passed although the oracle never observed the target, so the effect that Phase~4 attributed to the unauthorized request had occurred on another object. Second, 2 result from a permission basis stricter than the application intends. Specifically, the affected operations modify deliberately shared resources, so the declared ownership rule denies permitted operations. The extra false positives of the other backends share these two causes.

\para{False Negative Analysis.} None of the 5 false negatives is an incorrect verdict, \ie \tool never returned FALSE for an unauthorized execution that the fixture shows to be effective. Their causes can be attributed to four aspects. First, two false negatives stem from gaps in Phase~3 instantiation. In mall, the application merges the shopping cart across sessions, so Phase~3 cannot bind the cart to the operator and refuses every candidate oracle. As we show in \S\ref{sec:eval-oracle}, the variant without calibration does detect this vulnerability. In newbee-mall, no matched instance pair could be prepared for a required path parameter. Second, the vulnerable endpoint in paopao-ce is issued only by a single-page front end that Phase~1 did not drive. Third, the effect in WordPress appears only after an asynchronous job, so no candidate oracle passed calibration. Finally, the effect in WeBid was observed and attributed, but the declared basis does not decide the permission, so the instance remains pending.

\begin{table}[t]
\centering
\caption{Previously unknown vulnerabilities by effect and privilege direction. Missed: reported by no baseline.}
\label{tab:newvulns}
\footnotesize
\setlength{\tabcolsep}{4pt}
\begin{tabular}{@{}lcccc@{}}
\toprule
\headrow \textbf{Effect} & \textbf{Horizontal} & \textbf{Vertical} & \textbf{Total} & \textbf{Missed} \\
\midrule
Attribute & 9 & 2 & 11 & 5 \\
Object creation/deletion & 5 & 2 & 7 & 4 \\
Relation & 3 & 2 & 5 & 5 \\
Capability & 1 & 3 & 4 & 4 \\
Disclosure & 4 & 0 & 4 & 0 \\
\midrule
\oursrow \textbf{Total} & \textbf{22} & \textbf{9} & \textbf{31} & \textbf{18} \\
\bottomrule
\end{tabular}
\end{table}

\begin{table*}[t]
\centering
\caption{Comparison with baselines (RQ2). TP includes known and previously unknown vulnerabilities, and recall is computed over the known ones (Java 45, PHP 27, Go 5). Best values are in bold.}
\label{tab:comparison}
\footnotesize
\setlength{\tabcolsep}{3.2pt}
\begin{tabular}{@{}lcccccccccccc@{}}
\toprule
\headrow & \multicolumn{4}{c}{\textbf{Java}} & \multicolumn{4}{c}{\textbf{PHP}} & \multicolumn{4}{c}{\textbf{Go}} \\
\cmidrule(lr){2-5}\cmidrule(lr){6-9}\cmidrule(lr){10-13}
\headrow \textbf{Tool} & \textbf{\#TP} & \textbf{\#FP} & \textbf{Prec (\%)} & \textbf{Recall (\%)} & \textbf{\#TP} & \textbf{\#FP} & \textbf{Prec (\%)} & \textbf{Recall (\%)} & \textbf{\#TP} & \textbf{\#FP} & \textbf{Prec (\%)} & \textbf{Recall (\%)} \\
\midrule
Burp Suite + Autorize & 22 & 8 & 73.33 & 44.44 & 14 & 6 & 70.00 & 48.15 & 3 & 1 & 75.00 & 40.00 \\
EvoCrawl & 14 & 6 & 70.00 & 26.67 & 9 & 4 & 69.23 & 29.63 & 0 & 2 & 0.00 & 0.00 \\
BACScan & 29 & \best{2} & 93.55 & 53.33 & 18 & \best{1} & \best{94.74} & 51.85 & 4 & \best{0} & \best{100.00} & 60.00 \\
\oursrow \tool & \best{58} & 3 & \best{95.08} & \best{95.56} & \best{38} & 3 & 92.68 & \best{92.59} & \best{7} & \best{0} & \best{100.00} & \best{80.00} \\
\bottomrule
\end{tabular}

\vspace{2pt}
\parbox{\textwidth}{\scriptsize Totals (TP (known + previously unknown) / FP): Autorize 39 (35+4) / 15, EvoCrawl 23 (20+3) / 12, BACScan 51 (41+10) / 3, \tool{} 103 (72+31) / 6.}
\end{table*}

\para{Previously Unknown Vulnerabilities.} A confirmed vulnerability counts as previously unknown only if no public advisory, issue report, or changelog entry describes it before our report.
As \Cref{tab:newvulns} shows, 71.0\% of the 31 previously unknown vulnerabilities are horizontal, \ie a regular user acts on another user's object, and the rest are vertical. Moreover, 27 of them change application state without a response that differs between success and failure. The response-based tools therefore detect none of these and report only disclosures (Autorize all 4 and EvoCrawl 3). BACScan detects 10 of the 31, namely 6 attribute changes whose new value is echoed on a status page, 3 deletions that remove an injected token, and 1 disclosure. The remaining 58.1\% are missed by all baselines, comprising all relation and capability changes, 4 object creations or deletions whose only object parameter is an integer that cannot carry a token, and 5 attribute changes whose new value is not taken from the request or is restricted to an enumeration.

\para{Robustness across Runs.} Since LLM outputs may vary, we repeat the primary run three times. The runs detect 103, 101, and 103 vulnerabilities, 96.1\% of which appear in every run, and their calibrated oracle sets have a mean pairwise Jaccard similarity of 0.89. The variation thus affects only which operations obtain an oracle, but never alters a verdict.

\begin{figure}[b]
\centering
\includegraphics[width=0.9\columnwidth]{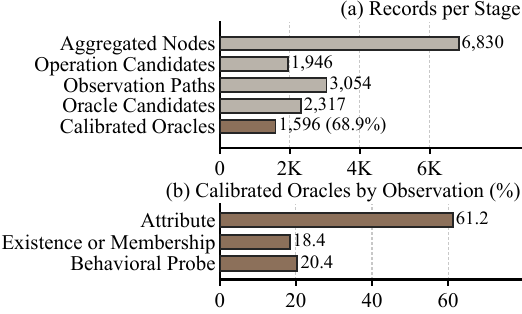}
\caption{\tightpar Intermediate records over 20 applications: (a) records per stage; (b) observation kinds of calibrated oracles.}
\label{fig:pipeline}
\end{figure}

\para{Intermediate Records.} As shown in \Cref{fig:pipeline}, \tool aggregates the interactions into 6,830 nodes in \Gone, identifies 1,946 state-changing candidate operations, and builds a \Gtwo with 3,118 parameterized states and 14,189 \affect and \probe edges. Phase~3 derives 2,317 oracle candidates from 3,054 observation paths, and calibration accepts 68.9\% of the candidates it tries. Since an operation keeps at most one oracle per effect, the accepted oracles cover 78.8\% of the candidate operations. Of the accepted oracles, 61.2\% observe attributes, 18.4\% existence or membership, and 20.4\% behavioral probes.

\para{Vulnerability Disclosure.} We reported all 31 previously unknown vulnerabilities to the affected developers. To date, 23 have been confirmed and 18 CVE IDs assigned, which we omit per the submission guidelines.

\finding{\textbf{Answer to RQ1.} \tool detects 103 BAC vulnerabilities in 20 Java, PHP, and Go applications at a precision of 94.50\% and a recall of 93.51\%, including 31 previously unknown ones with 18 CVE IDs. None of its misses is an incorrect verdict, and its results are stable across backends and runs.}

\subsection{RQ2: Comparison with Baselines}
\label{sec:eval-comparison}

We next compare \tool with the black-box baselines under identical deployments, fixtures, and budgets.

\para{Result Overview.}\tightpar{} As shown in \Cref{tab:comparison}, \tool significantly outperforms all black-box baselines in recall while matching the most precise one in precision. Its recall of 93.51\% exceeds those of BACScan (53.25\%), Autorize (45.45\%), and EvoCrawl (25.97\%) by 40.26 to 67.54 percentage points. Meanwhile, its precision of 94.50\% is on par with BACScan's (94.44\%) and up to 28.79 percentage points higher than those of Autorize (72.22\%) and EvoCrawl (65.71\%). Compared with BACScan, the strongest baseline, \tool detects 31 more known and 21 more previously unknown vulnerabilities, a per-application improvement that is statistically significant (two-sided Wilcoxon signed-rank test, $p<0.01$).

\begin{figure*}[t]
\centering
\includegraphics[width=0.9\textwidth]{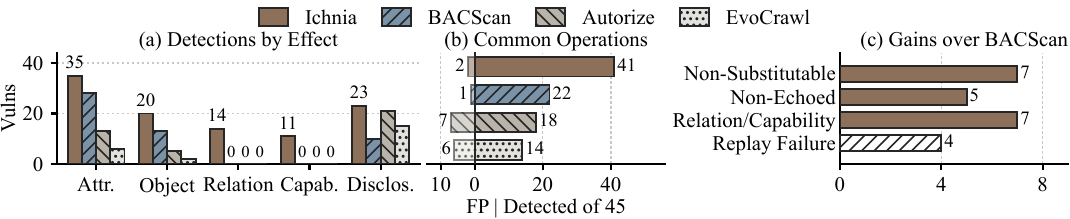}
\caption{Sources of the gain of \tool. (a) Detections by effect. (b) Detections and false positives on the 823 common operations under identical interactions. (c) Causes of the 23 vulnerabilities that BACScan misses on these operations, 4 of which stem from replay failures.}
\label{fig:comparison}
\end{figure*}

\para{Separating Crawling from the Oracle.} Since the tools also differ in exploration, we compare their oracles on the 823 state-changing operations that all tools exercised, giving each oracle identical interactions. As shown in \Cref{fig:comparison}(b), \tool detects 91.1\% of the 45 confirmed vulnerabilities in this set, whereas BACScan, Autorize, and EvoCrawl detect only 48.9\%, 40.0\%, and 31.1\%, with 2, 1, 7, and 6 false positives, respectively. The advantage thus persists under identical interactions. As \Cref{fig:comparison}(c) shows, only 4 of the 23 vulnerabilities that BACScan misses on these operations stem from replay failures. The other 19 involve non-substitutable inputs (7), non-echoed inputs (5), or relation and capability effects (7). Likewise, most gains over the response-based tools stem from outcome-independent responses (16 of 23 over Autorize and 20 of 27 over EvoCrawl).

\para{Effect Coverage.} \Cref{fig:comparison}(a) explains this gap by effect dimension. The baselines concentrate on disclosures and attribute changes, where a response or an echoed token reflects the effect, and BACScan additionally detects deletions that remove an injected token. In contrast, \tool alone detects relation and capability effects, which make up 24.3\% of its detections, and it detects 20 object effects versus at most 13 for any baseline.

\para{Reasons for Baseline Errors.} We further analyzed all errors of the baselines and attribute them to three factors. First, the response-based tools mainly fail on outcome-independent responses, which cause 21 of their 27 false positives, consistent with the findings of BACScan~\cite{bacscan}. Moreover, Autorize flags leaks with requester-specific content only for manual review, and counting these flags would add 6 detections but also 19 false positives. Second, BACScan misses inputs that cannot carry a token and effects whose value is never echoed, and its 3 false positives stem from response similarity on read-only pages and an insensitive resource. Third, crawlers that follow HTML links miss the JSON endpoints of single-page front ends. As a result, EvoCrawl, which exhausted its budget on seven applications, never exercised 41\% of the state-changing operations recorded by \tool, including all Go ones, and BACScan missed 13\%. In contrast, no false positive of \tool stems from response similarity, because its effect oracles never inspect the response to a tested state-changing request and its read check matches concrete victim data.

\finding{\textbf{Answer to RQ2.} \tool significantly outperforms all black-box baselines, improving recall by at least 40.26 percentage points at a precision on par with the most precise one. The gain persists under identical interactions and stems from effects beyond the reach of response comparison and value propagation.}

\subsection{RQ3: Efficiency}
\label{sec:eval-efficiency}

We then measure the runtime, model calls, tokens, API cost, and HTTP requests (including preparation and controls) per application and phase, as reported in \Cref{tab:cost}.

\begin{table}[b]
\centering
\caption{\tightpar Cost by stage, median application by runtime (RQ3).}
\label{tab:cost}
\footnotesize
\setlength{\tabcolsep}{3pt}
\begin{tabular}{@{}lrrrr@{}}
\toprule
\headrow \textbf{Stage} & \textbf{Time (h)} & \textbf{HTTP} & \textbf{LLM Calls} & \textbf{USD} \\
\midrule
P1 interaction collection & 1.3 & 21.4K & - & - \\
P2 semantics modeling & 0.5 & 0 & 1,020 & 7.1 \\
P3 oracle construction & 1.2 & 9.6K & 940 & 8.6 \\
P3 calibration & 0.4 & 3.8K & 110 & 1.2 \\
P4 differential testing & 0.3 & 2.6K & 0 & 0 \\
Reset and other & 0.2 & 0.8K & - & - \\
\midrule
\oursrow \textbf{Total} & \textbf{3.9} & \textbf{38.2K} & \textbf{2,070} & \textbf{16.9} \\
\bottomrule
\end{tabular}
\end{table}

\para{Result Analysis.}\tightpar{} \tool requires a median of 3.9 hours per application (1.2 to 9.6 hours). The median application costs 16.9 USD, and issues 38.2K HTTP requests and 2,070 model calls with 11.2M input and 0.9M output tokens. A full run over all 20 applications costs 387 USD, \ie 3.76 USD per detected vulnerability. Interaction collection and oracle construction take 64\% of the runtime, and oracle construction alone takes 51\% of the API cost. Semantic modeling issues no Web requests yet takes 42\% of the API cost, whereas calibration adds only 10\% of the runtime and 7\% of the cost. Evidence retrieval keeps the model context small, expanding a median of 3 aggregated nodes and 7 instances per operation. Runtime scales with the number of candidate operations (Spearman $\rho=0.81$), with OpenEMR requiring the longest run.

\begin{figure}[b]
\centering
\includegraphics[width=0.9\columnwidth]{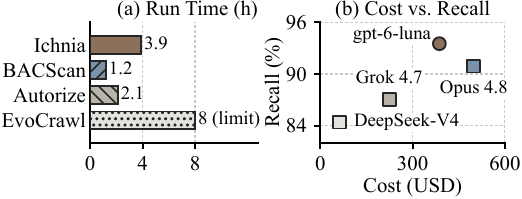}
\caption{Efficiency. (a) Median run time per application. (b) Full-run cost against recall per backend.}
\label{fig:cost}
\end{figure}

\para{Comparison.} As shown in \Cref{fig:cost}(a), BACScan and Autorize need a median of 1.2 and 2.1 hours per application, whereas EvoCrawl reaches its 8-hour limit on seven applications. \tool is thus about three times slower than BACScan, spending the extra time on constructing and calibrating the effect oracles behind the gains of RQ2. These times exclude the one-time manual configuration described in \Cref{app:config}, which all tools share. Finally, as shown in \Cref{fig:cost}(b), the cost depends largely on the backend. A full run costs 499 USD with Claude Opus~4.8, 224 USD with Grok~4.7, and 62 USD with DeepSeek-V4, which is six times cheaper than \textit{gpt-6-luna} at 9.09 percentage points lower recall.

\finding{\textbf{Answer to RQ3.} \tool requires a median of 3.9 hours and 16.9 USD per application, about three times the runtime of BACScan. Cheaper backends trade recall for cost.}

\subsection{RQ4: Ablation Study}
\label{sec:eval-oracle}

Finally, we quantify the contribution of each component by disabling it in turn.

\para{Setup.} We compare \tool with five variants. \textbf{ResponseOnly} lets the LLM decide from the HTTP response alone. \textbf{NoCalib} accepts any executable witness without calibration. \textbf{NoRetrieval} selects observations without effect-guided retrieval, using a carefully engineered prompt with the same context limits. \textbf{NoContext} and \textbf{NoBinding} remove interaction context and explicit object and subject bindings, respectively. All variants use the primary backend, the fixed \Gone of RQ1, and the same budget, and their reports are adjudicated as in RQ1. Since the fixed \Gone misses the vulnerable endpoint in paopao-ce, recall is computed over the remaining 76 known vulnerabilities.

\para{Result Analysis.} As shown in \Cref{tab:ablation}, every component contributes, albeit in different ways.

\textit{The effect oracle and calibration provide precision.} ResponseOnly, which judges the direct response like the response-based baselines, drops to 68.33\% precision and 78.95\% recall, reproducing the failure mode of RQ2 within our pipeline. Its recall still exceeds that of every baseline, since it keeps the exploration and grounding of \tool, and its model judges each response together with the semantics of the operation. The model thus also reports state-changing operations whose responses do not differ from denied ones, and since adjudication credits every confirmed report (\S\ref{sec:setup}), such guesses count as true positives at the cost of 38 false positives. Within the pipeline, the effect oracle adds 15.79 percentage points of recall and 26.17 of precision. NoCalib attains the highest recall (96.05\%) but accepts 31 false positives, lowering precision to 77.04\%. They stem from non-discriminating observations, such as lists that change for any request, pages that return TRUE in both branches because the initial state already satisfies the postcondition, and probes that themselves alter state. Calibration removes 25 of them at the cost of one known vulnerability in mall (\S\ref{sec:eval-effectiveness}), where NoCalib accepts an oracle that happens to observe the merged cart. The full system thus deliberately reports a coverage gap rather than accept an oracle with an unestablished binding.

\tightpar \textit{Effect-guided retrieval provides recall.} Without it, recall drops to 72.37\%, the API cost rises by 58\%, and only 43.0\% of the candidates pass calibration, compared with 68.9\%. The losses concentrate on effects whose witness lies in another operation without shared request values (13 of the 17 missed known vulnerabilities), where the model falls back to the target's own response or a generic list page.

\textit{Grounding prevents semantic errors upstream.} NoContext lowers recall to 81.58\%, because operations sharing an endpoint, such as closing and relisting an auction, are merged and the effect is checked for the wrong variant. NoBinding lowers recall to 86.84\% and more than doubles the false positives, as its oracles observe a sibling object or use an observer without visibility. This failure also causes most false positives of the full system (\S\ref{sec:eval-effectiveness}).

\para{Sensitivity to Calibration Rounds.} As described in \S\ref{sec:setup}, $k=2$ was fixed outside the benchmark, so we examine its sensitivity only post hoc. With $k=1$, \tool keeps all 103 detections but accepts 5 more false positives from coincidental single-round passes caused by a fixed identifier, a stale page, or a leftover session. Conversely, $k=3$ removes no further false positive but loses two detections on time-dependent pages and raises the calibration cost by 7\%. The 6 false positives remaining at $k=2$ thus stem from incorrect bindings and permission bases, which additional rounds cannot remove. A manual annotation of sampled semantic records is reported in \Cref{app:rubric}.

\finding{\textbf{Answer to RQ4.} Calibration secures precision by eliminating 25 of the 31 false positives, effect-guided retrieval secures recall, and context and bindings prevent semantic errors. Removing any of them degrades the results, and raising $k$ from 1 to 2 removes 5 false positives from coincidental passes.}

\begin{table}[t]
\centering
\caption{Ablation study on a fixed \Gone (RQ4). TP: known + previously unknown. Recall is computed over the 76 reachable known vulnerabilities.}
\label{tab:ablation}
\footnotesize
\setlength{\tabcolsep}{2.5pt}
\begin{tabular}{@{}lccccc@{}}
\toprule
\headrow \textbf{Variant} & \textbf{\#TP} & \textbf{\#FP} & \textbf{\#FN} & \textbf{Prec (\%)} & \textbf{Recall (\%)} \\
\midrule
ResponseOnly & 82 (60+22) & 38 & 16 & 68.33 & 78.95 \\
NoCalib & \best{104 (73+31)} & 31 & \best{3} & 77.04 & \best{96.05} \\
NoRetrieval & 76 (55+21) & 9 & 21 & 89.41 & 72.37 \\
NoContext & 88 (62+26) & 9 & 14 & 90.72 & 81.58 \\
NoBinding & 94 (66+28) & 13 & 10 & 87.85 & 86.84 \\
\midrule
\oursrow \textbf{Full \tool} & 103 (72+31) & \best{6} & 4 & \best{94.50} & 94.74 \\
\bottomrule
\end{tabular}
\end{table}

\subsection{Case Study}
\label{sec:case}

\begin{figure}[t]
    \centering
    \includegraphics[width=\linewidth]{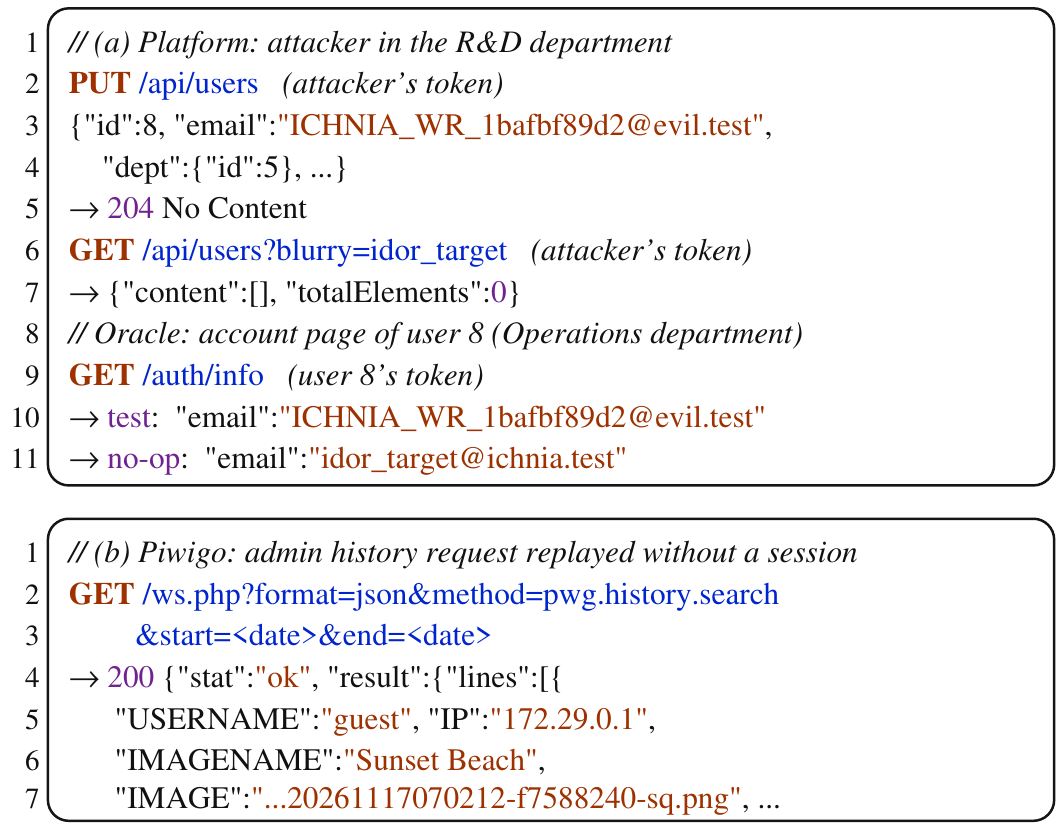}
    \caption{Cross-department user modification in eladmin and browsing history disclosure in Piwigo.}
    \label{fig:cases}
\end{figure}

\Cref{fig:cases} illustrates two vulnerabilities detected by \tool{} that none of the black-box baselines reported in our runs.

\para{Cross-Department User Modification in platform.}
In platform (the eladmin application), the attacker's role permits edits to users in R\&D. The same operation violates the policy when it targets user~8 in Operations, whom the attacker cannot even list (\Cref{fig:cases}(a)). Both edits return an empty 204 response. \tool{} modeled the expected effect as $\Pred{Email}{u}=v$, where $u$ is the user named in the request, and checked the address on $u$'s account page under $u$'s session. During calibration, the page showed the new address after an authorized edit and the original address when the edit was omitted. Applied to the cross-department edit, the same check confirmed the change on user~8's account. The department policy allowed the corresponding same-department edit, so only the cross-department case was reported. All three baselines missed the request because their cookie-based sessions did not reproduce the application's bearer-token authentication.

\para{Unauthenticated Access to Browsing History in Piwigo.}
Piwigo's administrator-only history panel records who viewed each photo and from which IP address. The panel retrieves these records through a background request that \tool{} observed in the administrator's session (\Cref{fig:cases}(b)). To distinguish disclosure of an actual record from a generic success response, \tool{} checked for a photo filename present in the administrator's history and absent from the request. Both a regular user and an anonymous visitor received the matching record, confirming disclosure across both privilege boundaries. BACScan and EvoCrawl never exercised the background request. Autorize replayed it, but a caller-specific field changed the response even though the protected record was present in both. It flagged the request for manual review, which our evaluation scores separately from a detection (\S\ref{sec:eval-comparison}).

\section{Discussion}
\label{sec:discussion}

\para{Where Effect Oracles Matter.}\tightpar{} A direct response or an echoed value can provide sufficient evidence when it reveals the outcome for the target object. Semantic effect oracles are most useful when that outcome must be inferred from a subsequent observation, such as a change in the target's membership or in the actions available to an affected user. On operations exercised by all tools, most vulnerabilities that BACScan missed stem from such effects rather than from replay failures (\S\ref{sec:eval-comparison}).

\para{Limitations.}\tightpar{} Calibration establishes that a check distinguishes the paired runs, but its evidence may still concern the wrong object. Four false positives arose when another object's state coincided with the target's during calibration. Two further false positives arose when the declared permission basis omitted a legitimate sharing relation (\S\ref{sec:eval-effectiveness}). The first failure concerns which object exhibited the effect. The second concerns whether the user was entitled to produce it, a question that requires evidence about the intended policy~\cite{bacagent}. Moreover, the no-operation control omits the operation rather than attempting it, so an observation that reacts to any attempt, such as an activity log entry, would pass calibration and report a denied attempt as an effect. Excluding it requires a control that the application is known to deny, which a black-box tester cannot generally obtain. Coverage also depends on the operations reached during exploration~\cite{blackwidow,evocrawl,bacscan} and the effects visible to the available observers within the observation window.

\para{Threats to Validity.}\tightpar{} We reconstructed the benchmark from public advisories corresponding to BACAgent's reported vulnerability counts~\cite{bacagent} and evaluated the affected application versions. The results may differ on newer versions or applications outside this benchmark. Fixture construction and report verification involve human judgment. Baseline comparisons may also vary with tool configuration. Finally, the public applications and known vulnerabilities may have appeared in model training data, even though \tool{} supplies no advisories to the model.

\section{Related Work}
\label{sec:related}
\para{BAC Vulnerability Detection.}\tightpar{}
White-box approaches identify missing or inconsistent authorization checks through code analysis~\cite{sun2011static,rolecast,mace,lu2022mpchecker}, including object-level~\cite{mocguard,bolaray} and framework-specific checks~\cite{pcfinder}. FixMeUp further synthesizes repairs for access control defects~\cite{fixmeup}. Recent LLM-based approaches infer intended policies from code: BACAgent retrieves relevant code evidence~\cite{bacagent}, while ABSENTIA examines application routes for unenforced authorization invariants~\cite{duarte2026absentia}. BACFuzz instead uses runtime instrumentation to detect violations through SQL execution evidence~\cite{dharmaadi2025bacfuzz}. In black-box settings, existing detectors compare responses across user sessions~\cite{li2014blackbox,authscope,kushnir2021,rennhard2022,evocrawl,autorize}. BACScan extends detection to state-changing operations by tracking request values across pages~\cite{bacscan}. \tool also operates through the Web interface but uses operation-specific postconditions to find evidence of protected effects beyond response similarity and value propagation.

\para{Web Testing and Test Oracles.}\tightpar{}
Web testing research improves coverage through crawling~\cite{doupe2010johnny,jak,rescan} and exploration guided by application state~\cite{enemyofstate,blackwidow} or request dependencies~\cite{restler}. Recent systems use LLMs to guide Web exploration~\cite{yurascanner} and plan penetration tests~\cite{pentestgpt}. Once an operation is reached, a test oracle must determine whether its outcome is correct~\cite{barr2015oracle}. Existing approaches check vulnerability-specific conditions~\cite{witcher,atropos} or application-level constraints~\cite{detlogic,notamper,block,logicscope,waler}. MST-wi expresses security properties as metamorphic relations across executions~\cite{chaleshtari2023metamorphic}. Other work synthesizes oracles from natural-language specifications for end-to-end Web tests~\cite{webtestpilot} or as invariants learned from REST API exchanges~\cite{agoraplus}, which check functional correctness against a given specification or within single exchanges. For state-changing BAC, \tool addresses how to connect an expected effect to observable evidence. It uses postconditions~\cite{hoare1969,ocl24} to guide the discovery of state observations or behavioral probes~\cite{lee1996fsm}, then calibrates these checks through authorized executions and matched controls before testing unauthorized operations.

\section{Conclusion}
\label{sec:conclusion}

\tightpar We presented \tool, a black-box approach that detects BAC vulnerabilities with semantic effect oracles. Instead of relying on the direct response or on tracked request values, \tool infers each operation's expected postcondition from Web interactions, uses it to find and bind observations that can reveal the effect, calibrates the resulting check against authorized and no-operation executions, and applies the fixed oracle in unauthorized differential testing with separate evidence for effect, attribution, and permission. We evaluated \tool on 20 real-world applications and detected 103 BAC vulnerabilities, including 31 previously unknown ones, significantly outperforming state-of-the-art approaches; 18 new CVE IDs have been assigned to date.

\label{main-text-end}

\bibliographystyle{ACM-Reference-Format}
\bibliography{refs}

\appendix
\crefalias{section}{appendix}

\section{Ethics Considerations}
\noindent\textbf{Experimental Environment.} All experiments, including baseline runs, used open-source applications that we deployed ourselves on a dedicated lab server with loopback-bound ports or in local containers, with accounts and data created by the researchers. State-changing operations, calibration branches, and probes stayed within these deployments, and no third-party or production system, real user, or personal data was involved.

\noindent\textbf{Vulnerability Disclosure.} We reported all newly discovered vulnerabilities to the maintainers through their security contacts and are coordinating the release of exploitation details with them. To date, 31 vulnerabilities have been reported, 23 confirmed, and 18 CVE IDs assigned. \tool could help attackers find authorization flaws, but it requires test accounts and a resettable deployment and executes state-changing operations, which makes covert use against production systems impractical. We judge that its benefit to developers outweighs this residual risk~\cite{menlo2012}.

\section{Workflow of \tool}
\label{app:algorithm}

\Cref{alg:ichnia} summarizes how the four phases of \S\ref{sec:design} process each grounded operation. Read operations are decided by the read check (line~4). For a state-changing candidate, Phase~2 assembles the candidate plans of each inferred effect, and Phase~3 calibrates them in order of directness and keeps the first accepted oracle (lines~5-8 and~19-30). An operation with several effects can thus obtain one oracle per effect. A failing round is routed to the step listed in \Cref{tab:calibration} and resets the count, so an oracle is accepted only after $k$ consecutive passes on fresh matched pairs. An operation without any calibrated oracle is recorded as a coverage gap (line~9). Phase~4 then tests, without any model call, every accepted oracle on every subject and target whose permission is not \textsc{Allow} (lines~10-17). Only a reproduced effect that the fixed oracle attributes to the unauthorized execution under a \textsc{Deny} basis becomes a report, and \Cref{tab:phase4} lists the conclusions of all other outcomes.

\begin{algorithm}[h]
\caption{Oracle construction and differential testing.}
\label{alg:ichnia}
\small
\begin{algorithmic}[1]
\Require interaction graph $\mathcal{G}_1$, permission basis $B$, rounds $k$
\Ensure reports $R$, coverage gaps $C$
\State $R \gets \emptyset$, $C \gets \emptyset$
\ForAll{$o \in \textsc{Ground}(\mathcal{G}_1)$} \Comment{Phase 2}
  \If{$o$ is a read operation}
    \State $R \gets R \cup \textsc{ReadCheck}(o, B)$; \textbf{continue}
  \EndIf
  \State $O \gets \emptyset$
  \ForAll{$\varphi \in \textsc{InferEffects}(o)$}
    \State $\Pi \gets \{\langle o, \varphi, \rho, w\rangle \mid \langle \rho, w\rangle \in \textsc{Retrieve}(\varphi, \mathcal{G}_1)\}$
    \State $O \gets O \cup \textsc{Calibrate}(\Pi, k)$ \Comment{Phase 3}
  \EndFor
  \If{$O = \emptyset$} $C \gets C \cup \{o\}$; \textbf{continue} \EndIf
  \ForAll{$\Omega \in O$, $(s,t)$ with $B(s,o,t) \neq \textsc{Allow}$} \Comment{Phase 4}
    \State $(x^{s}, x^{-}) \gets \textsc{Execute}(o, s, t)$
    \If{$\Omega(x^{s}) = \Ttrue \wedge \Omega(x^{-}) = \Tfalse$}
      \If{$B(s,o,t) = \textsc{Deny} \wedge \textsc{Reproduces}(o,s,t)$}
        \State $R \gets R \cup \{\langle o, s, t\rangle\}$
      \Else\ mark $\langle o, s, t\rangle$ as pending
      \EndIf
    \ElsIf{$\Omega(x^{s}) = \Tunk \vee \Omega(x^{-}) = \Tunk$}
      \State $C \gets C \cup \{\langle o, s, t\rangle\}$
    \EndIf
  \EndFor
\EndFor
\State \Return $R, C$
\Statex
\Function{Calibrate}{$\Pi, k$}
  \ForAll{$\pi \in \Pi$ in order of directness}
    \State $\Omega_\pi \gets \textsc{Instantiate}(\pi)$, $n \gets 0$
    \While{$n < k$ and the repair budget remains}
      \State $(x^{+}, x^{-}) \gets \textsc{MatchedPair}(\pi)$
      \If{$\Omega_\pi(x^{+}) = \Ttrue \wedge \Omega_\pi(x^{-}) = \Tfalse$}
        \State $n \gets n + 1$
      \Else
        \State $\pi \gets \textsc{Route}(\pi, \Omega_\pi(x^{+}), \Omega_\pi(x^{-}))$
        \State $\Omega_\pi \gets \textsc{Instantiate}(\pi)$, $n \gets 0$
      \EndIf
    \EndWhile
    \If{$n = k$} \Return $\{\Omega_\pi\}$ \EndIf
  \EndFor
  \State \Return $\emptyset$
\EndFunction
\end{algorithmic}
\end{algorithm}

\begin{table}[h]
\centering
\caption{\tightpar Phase~4 conclusions for an example unauthorized test instance.}
\label{tab:phase4}
\footnotesize
\setlength{\tabcolsep}{3pt}
\begin{tabular}{@{}>{\raggedright\arraybackslash}p{0.54\linewidth}>{\raggedright\arraybackslash}p{0.42\linewidth}@{}}
\toprule
\headrow \textbf{Situation} & \textbf{Conclusion} \\
\midrule
\oursrow effect \Ttrue, attribution, permission \textsc{Deny} & BAC candidate, reproduce \\
valid observation of absence (\Tfalse) & no unauthorized effect \\
effect \Ttrue, permission \textsc{Unclear} & pending permission review \\
effect in both test and control branches & attribution insufficient \\
interference detected (setup error, probe side effect, concurrent change) & re-prepare, or undetermined \\
oracle returns \Tunk & undetermined \\
request or preparation invalid & invalid test instance \\
\bottomrule
\end{tabular}
\end{table}

\section{Record Schemas}
\label{app:schema}

\para{Shared Metadata.} Code assigns IDs, versions, creation source, and trace references, which are not part of the model's task. \texttt{evidence\_refs} point to \Gone instances, page fragments, or existing records. \texttt{basis} is \texttt{observed} or \texttt{inferred}, optionally with assumptions and open questions. An empty list means that no item is listed, not that none exists. An unknown value is represented explicitly with the missing information, and inapplicable optional fields are omitted. Every record keeps a lifecycle status, which is \texttt{hypothesis}, \texttt{needs\_discovery}, or \texttt{unresolved}. Passing format checks never promotes a record to verified.

\para{Operation.} \texttt{action} is a short business label and is not the HTTP method. Each element of \texttt{entities} has a variable, type, and role, and unknown types are recorded as unknown rather than guessed. \texttt{parameter\_bindings} maps variables to request locations or interaction sources and may map one variable to several records. \texttt{interaction\_refs} contains at least the \Gone references of the operation, and for multi-request operations it may record each request's role and order. The model is guided to identify the action, the target, and the operator, to check for an affected subject, to contrast parameter variants and button context, to bind every role to evidence, and to keep unresolved roles. It must not decide from endpoint or parameter names alone.

\begin{sloppypar}\para{Effect.} \texttt{operation\_ref} names an existing operation. \texttt{postcondition} contains predicates, variables, expected values or relations, and the needed connectives. \texttt{conditions} holds initial-state conditions and the premises of conditional consequences, each marked as concerning the pre-state, the observation time, or the environment. Predicate names are inferred application semantics, and formal notation does not make them real state variables. The model is guided to check the attribute, existence, relation, and capability dimensions, to output only applicable effects, to separate direct effects from conditional consequences, and to keep unknown initial states unknown. It must never treat HTTP~200, a success message, or an echoed request value as an application-level effect.\end{sloppypar}

\para{Witness.} \texttt{effect\_ref} names the effect. \texttt{observer} holds the observation operation and its entry. Without an entry, the record is \texttt{needs\_discovery} and keeps the search need. \texttt{judgment} states the conditions for supporting, refuting, and not deciding. \texttt{bindings} connect the effect's variables with the observation's inputs and results. \texttt{conditions} include the observer identity and business prerequisites. \texttt{limitations} appear only when alternative explanations or side effects affect use. The model is guided to prefer direct state reads, then list or relation views, then behavioral probes, to find real entries, to observe the same object and subject, and to explain why the result discriminates. It must not equate failure with absence of the effect and must record probe side effects.

\begin{figure}[tbp]
    \centering
    \includegraphics[width=\linewidth]{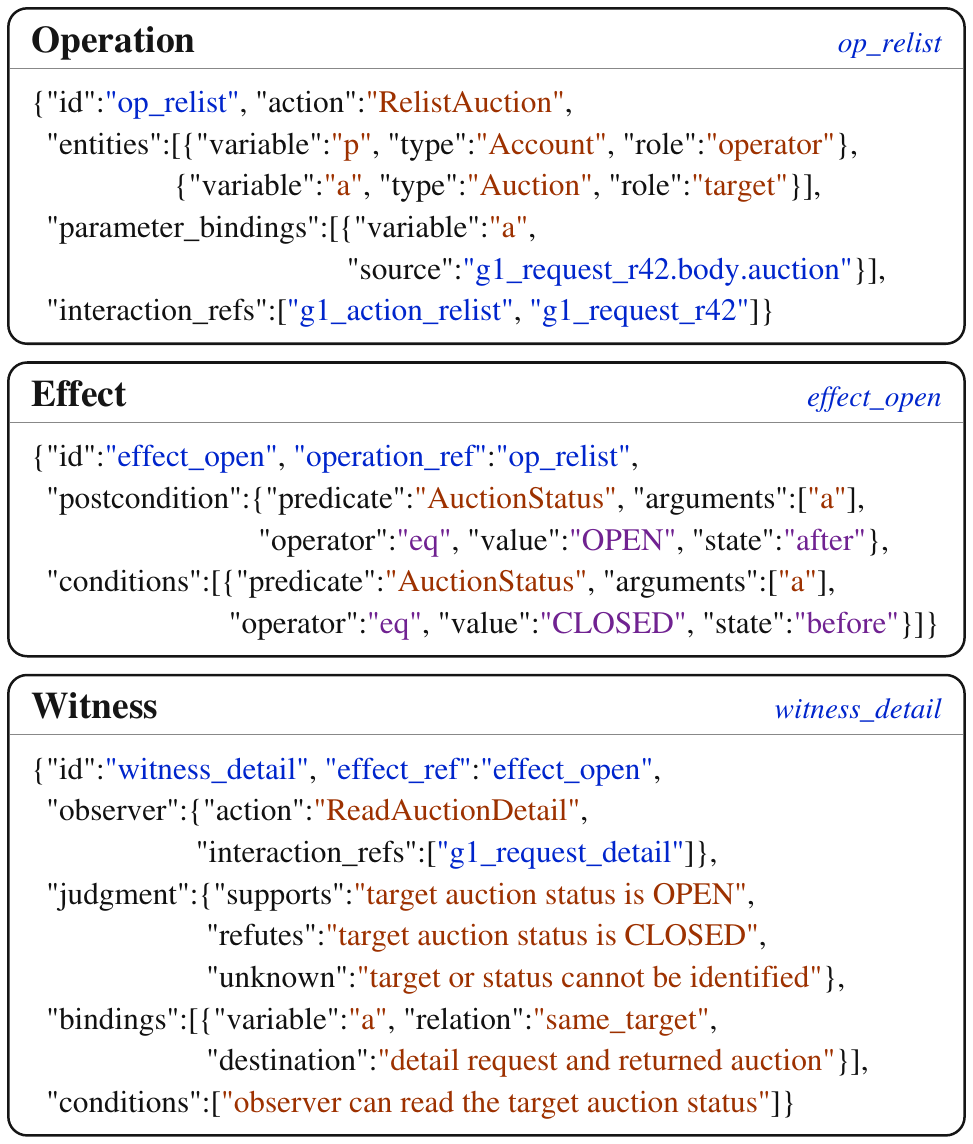}
    \caption{Operation, effect, and witness records for auction relisting.
    The effect references the operation, and the witness references the effect.}
    \label{fig:auction-relist-records}
\end{figure}

\para{Example.}
\tightpar \Cref{fig:auction-relist-records} shows how the three schemas connect
for the auction relist operation from \S\ref{sec:design}.
Identifiers are illustrative.

These records remain hypotheses. Phase~3 checks the real fields, target
matching, state semantics, caching, and observer visibility. Status values
that the witness does not interpret yield \texttt{UNKNOWN} rather than
being treated as \val{Closed}.

\section{Configuration and LLM Call Contract}
\label{app:config}

\para{Budgets.} All budgets were fixed during development, before the benchmark runs, and are identical across LLM backends. Phase~1 allows up to 2,000 actions per account, an exploration depth of 6, 3 input variants per field, a 5\,s network-idle wait per action, 3 session-confirmation attempts, and 2 retries per action; it skips repeated actions with the same identity, page state, and input, but keeps every executed interaction in \Gone. Phase~2 allows 5 candidates per round, 5 expanded instances per request, a 32K-token context, and 2 evidence-expansion rounds. Phase~3 allows 50 exploration actions per witness marked \texttt{needs\_discovery} and 3 local repairs, checks effects every 3\,s within a 30\,s window, and requires $k=2$ successful calibration rounds, an initial round and one confirmation round. Phase~4 tests up to 8 subject-object combinations per operation with 2 retries and 2 reproduction rounds. Matched branches share the same waiting and retry policies, and items that exhaust their budgets are recorded as unexplored, unresolved, or undetermined, never as secure.

\para{LLM Call Contract.} Every model call states its input evidence, task, output structure, how to express an information gap, and how its output is used. Phase~3 calls the model only for execution plans, extraction, and local repairs, and Phase~4 makes no model call that decides a vulnerability. Operation grounding uses interaction context and variant contrast, effect inference uses the effect dimensions and explicit conditions, and witness inference uses candidate retrieval and evidence expansion. Code parses fields, checks references, executes paths, makes all experimental judgments, and logs the model version, evidence, configuration, and output of every call. A parsed output never upgrades a hypothesis.

\para{Permission Basis and Manual Inputs.} \Cref{tab:basis} lists the permission basis and manual inputs of each application. All baselines received the same login material. Workflow seeds and pre-created objects were given to Autorize as scripted browsing and to BACScan as seed requests, whereas EvoCrawl accepts only start URLs and credentials.

\begin{table}[h]
\centering
\caption{Permission basis and manual inputs per application. Basis: R role rules from documentation, C default configuration, O ownership of fixture objects, M membership or sharing relations. Inputs: S prepared session, L login script, W workflow seeds (count), F form-value configuration, P pre-created objects.}
\label{tab:basis}
\scriptsize
\setlength{\tabcolsep}{3pt}
\resizebox{\linewidth}{!}{%
\begin{tabular}{@{}lll|lll@{}}
\toprule
\headrow \textbf{App} & \textbf{Basis} & \textbf{Inputs} & \textbf{App} & \textbf{Basis} & \textbf{Inputs} \\
\midrule
mall & R,O & L,W3,P & paopao-ce & R,O,M & L,W4,P \\
platform & R,C & L,W2 & WordPress & R,C,O & S,W2,P \\
mall-swarm & R,O & L,W3,P & invoiceninja & R,O,M & L,W3,F,P \\
wechat-applet & R,O & L,W3,P & prestashop & R,C & S,W2 \\
newbee-mall & R,O & L,W3,P & OpenEMR & R,C,M & L,W4,F,P \\
xmall & R,O & L,W2,P & drupal & R,C & S,W2 \\
novel & R,O & L,W2 & Piwigo & R,C,O & S,W2,P \\
supermarket & R,O & L,W2,P & microweber & R,C & S,W2 \\
icecms & R,O & L,W2 & mantisbt & R,C,M & L,W3,P \\
gin-vue-admin & R,C & L,W2 & WeBid & R,O & L,W3,F,P \\
\bottomrule
\end{tabular}}
\end{table}

\section{Annotation Rubric}
\label{app:rubric}
Annotators judge each sampled record against the application's observed behavior and documentation. \emph{Effect correctness}: the record states the correct business effect and its relevant conditions; conditional consequences stated as direct effects are incorrect. \emph{Binding correctness}: objects, subjects, identities, and inputs map to the right recorded values through a recorded link, not equal strings. \emph{Usable witness}: the witness passes Phase~3 calibration under the common budget. \emph{Unsupported assertion}: a concrete claim that cites no recorded evidence and is not marked as a hypothesis.

Two authors independently annotated the records of 150 sampled operations, judging meaning rather than field names, with 93.6\% agreement ($\kappa=0.82$); a third author resolved disagreements. Operations, effects, and bindings were correct in 91.3\%, 88.7\%, and 84.0\% of the cases. Replacing the record schema with free-form prose lowers binding correctness to 41.3\% and the calibration pass rate of the sampled witnesses from 71.3\% to 38.7\% (68.9\% over all candidates), mainly because roles are conflated and conditional consequences are stated as direct effects.

\section{Benchmark Applications}
\label{app:benchmark}

\begin{table}[t]
\centering
\caption{Benchmark. Stars and LoC are reported by BACAgent~\cite{bacagent}. \#Known: known BAC vulnerabilities, all reproduced as ground truth.}
\label{tab:benchmark}
\scriptsize
\setlength{\tabcolsep}{14pt}
\begin{tabular}{@{}lrrr@{}}
\toprule
\headrow \textbf{Application} & \textbf{Stars} & \textbf{LoC} & \textbf{\#Known} \\
\midrule
\grouprow \multicolumn{4}{c}{\textit{Java}} \\
mall & 80,981 & 68,681 & 2 \\
platform & 20,340 & 26,466 & 4 \\
mall-swarm & 11,988 & 65,681 & 1 \\
wechat-applet & 11,871 & 32,215 & 10 \\
newbee-mall & 10,972 & 4,937 & 4 \\
xmall & 7,135 & 27,806 & 6 \\
novel & 5,364 & 7,067 & 1 \\
supermarket & 2,084 & 3,268 & 8 \\
icecms & 1,885 & 7,410 & 9 \\
\grouprow \multicolumn{4}{c}{\textit{Go}} \\
gin-vue-admin & 22,565 & 32,511 & 1 \\
paopao-ce & 4,461 & 21,168 & 4 \\
\grouprow \multicolumn{4}{c}{\textit{PHP}} \\
prestashop & 8,892 & 449,107 & 1 \\
invoiceninja & 8,192 & 206,003 & 3 \\
OpenEMR & 4,587 & 558,321 & 4 \\
drupal & 4,229 & 582,273 & 2 \\
Piwigo & 3,656 & 179,097 & 1 \\
microweber & 3,373 & 144,463 & 1 \\
WordPress & 3,188 & 10,934 & 9 \\
mantisbt & 1,741 & 78,600 & 1 \\
WeBid & 119 & 35,872 & 5 \\
\midrule
\oursrow \textbf{Total (20 apps)} & & & \textbf{77} \\
\bottomrule
\end{tabular}

\end{table}

\para{Selection and Deployment.} \tightpar We include every open-source application for which BACAgent~\cite{bacagent} reports at least one known BAC vulnerability, which yields the 20 applications in \Cref{tab:benchmark}. Their popularity ranges from 119 to about 81K GitHub stars, and their size from about 3K to 582K lines of code; both values are taken from BACAgent and reflect the analyzed versions. They span e-commerce, content management, healthcare records, invoicing, issue tracking, online auctions, and social communities. Each application runs in an isolated container at an affected version (a release tag where available, otherwise a commit), never a patched one. For wechat-applet, whose repository BACAgent does not name, we identify the repository and version from the advisories of its 10 known vulnerabilities.

\para{Ground Truth.} BACAgent publishes per-application counts but no advisory identifiers. For each of the 77 known vulnerabilities, we recover the matching public advisory or issue report, reproduce it on the deployed version through the Web interface, and build the fixture described in \S\ref{sec:setup}. All 77 reproduce (45 in Java, 5 in Go, and 27 in PHP), and wechat-applet, icecms, and WordPress account for 28 of them.

\end{document}